\documentclass[reprint,prb,superscriptaddress,amsmath,amssymb]{revtex4-2}

\usepackage[T1]{fontenc}
\usepackage{newtxtext,newtxmath}
\usepackage{graphicx}
\usepackage{dcolumn}
\usepackage{bm}
\usepackage{mathtools}
\usepackage{booktabs}
\usepackage{xcolor}
\usepackage[colorlinks=true,citecolor=blue,linkcolor=blue,urlcolor=blue]{hyperref}

\newcommand{\eff}{\mathrm{eff}}
\newcommand{\var}{\mathrm{var}}

\begin{document}

\title{Opposite Effects of Band Geometry on Charge Order in Massive Dirac Landau Levels}

\author{Hao Sun}
\email{sun.hao@ustc.edu}
\affiliation{PKU–Longgang Joint Laboratory for Advanced Quantum Technology, China 325802}

\date{\today}

\begin{abstract}
Quantum geometry is increasingly viewed as a control parameter for electron crystallization, but in most settings its effect is entangled with band dispersion. Landau levels offer a clean separation: the dispersion is quenched and the geometry of a level enters only through its cyclotron form factor. We use massive Dirac electrons, whose dimensionless mass $\eta=\Delta\ell_B/\hbar v$ interpolates continuously between Dirac and parabolic Landau levels, to ask whether band geometry promotes or suppresses charge order. The answer depends on the reference state. For a partially filled level, we show that the projected Hartree--Fock interaction decomposes exactly into an average over cyclotron orbitals plus a term proportional to the orbital-mixing variance, whose kernel is the interaction of the cyclotron-transition density. The charge-density-wave wave vector is set by the cyclotron spread $s=\langle\xi^2\rangle/\ell_B^2$, $Q^*\simeq j_{0,1}/\sqrt{s}$, while spinor-induced mixing always deepens the instability, by up to $13\%$ relative to the parabolic counterpart level, and reshapes the Wigner--bubble--stripe phase diagram. For a filled zero-mode level, time-dependent Hartree--Fock with a frozen Dirac sea shows the opposite trend: the massless limit has no finite-wave-vector soft mode at any coupling, and at finite mass the critical coupling, measured in units of the first excitation gap, exceeds the parabolic value $\kappa_c=15.47$. Separating spinor and spectrum shows that the spinor geometry is strongly stabilizing, acting through the exchange channel, whereas the compressed Dirac spectrum is destabilizing. Both conclusions survive gate screening and random-phase screening by the Dirac sea; the latter removes the soft mode altogether for $\eta\lesssim3.5$.
\end{abstract}

\maketitle

\section{Introduction}
A two-dimensional electron system forms a Wigner crystal when the Coulomb energy dominates the kinetic energy~\cite{Wigner1934,Tanatar1989,Drummond2009}. A magnetic field quenches the kinetic energy into Landau levels (LLs), and electron crystals and charge-density waves (CDWs) then appear inside a single partially filled level~\cite{FPA1979,Yoshioka1979,Lam1984}. Magnetic-field-induced Wigner solids were identified early on~\cite{Andrei1988} and have recently been imaged directly~\cite{Tsui2024}, and zero-field crystals have been reported in monolayer semiconductors~\cite{Smolenski2021}. In high LLs, Hartree--Fock (HF) theory predicts a sequence of Wigner crystals, bubble crystals and stripes~\cite{KFS1996,FKS1996}, and it becomes asymptotically exact as the level index grows~\cite{Moessner1996}; exact diagonalization and density-matrix renormalization group studies have confirmed the main features at intermediate indices~\cite{Rezayi1999,Haldane2000,Shibata2001}, and anisotropic transport and reentrant integer quantum Hall states provide the corresponding experimental evidence~\cite{Lilly1999,Du1999,Cooper1999}. At integer filling, the same physics appears as a softening of the magnetoexciton (magnetoroton) mode at a finite wave vector~\cite{Kallin1984,GMP1986,Cote1991}.

In parallel, the quantum geometry of Bloch bands---Berry curvature and quantum metric---has emerged as an organizing principle for correlated phases in flat bands~\cite{Provost1980,Resta2011,Xiao2010,Roy2014}. Bands with lowest-LL-like (``ideal'') geometry favor fractional Chern liquids~\cite{Jackson2015,Wang2021}, and such liquids have now been observed at zero field~\cite{Lu2024}, whereas concentrated Berry curvature can turn a Wigner crystal into an anomalous Hall crystal~\cite{Dong2024,Soejima2024,Tan2024}, the zero-field analog of the Hall crystal~\cite{Tesanovic1989}. Minimal continuum models now make the role of geometry in crystallization quantitative. In $\lambda$-jellium, a parabolic band dressed with a tunable momentum-space texture~\cite{Soejima2025}, quantum geometry strongly promotes crystallization, both in neural-network variational Monte Carlo~\cite{Valenti2025} and in time-dependent Hartree--Fock (TDHF), where it moves the liquid--crystal boundary to higher density~\cite{Froese2026}. In ideal flat Chern bands, non-uniform geometry likewise favors generalized Wigner crystals over fractional Chern liquids, with the phase boundary set by the zero-point spread of the crystal orbitals~\cite{MoralesDuran2026}. Related continuum models show that geometry also reshapes the crystals themselves, producing halo, hollow and paired crystals~\cite{Soejima2025,Desrochers2026,Zhuang2026,Zverevich2026}. In all of these settings the electron gas starts from a partially filled band, and the geometry, the dispersion and the interaction scale vary together. Two questions are therefore open: whether the favorable effect of geometry can be traced to an exact mechanism, and whether it persists for other reference states.

Landau levels are a natural laboratory for these questions. The dispersion is quenched, and all information about the band wave functions enters the projected problem through a single object, the cyclotron form factor of the level. Massive Dirac electrons~\cite{CastroNeto2009,Goerbig2011} make this form factor tunable. Their LLs are spinors that mix two adjacent cyclotron orbitals with a weight set by the mass; the dimensionless mass $\eta=\Delta\ell_B/\hbar v$ interpolates between Dirac ($\eta=0$) and parabolic ($\eta\to\infty$) levels, and the effective LL-mixing coupling $\kappa_\eff=\alpha_D\eta$ can be held fixed while $\eta$ varies. Charge order in the massless (graphene) case has been studied in HF, including Wigner and bubble crystals~\cite{Zhang2007}, valley-skyrmion crystals~\cite{Cote2008} and LL mixing~\cite{Zhang2008,WangJ2008}, and beyond HF~\cite{Knoester2016}; here we use the mass as a continuous geometric knob.

Our main result is that band geometry acts on charge order in opposite directions depending on the reference state:
(i) In a \emph{partially filled} level, the projected HF interaction separates exactly into an orbital average and a mixing term. The CDW wave vector is fixed by the cyclotron spread, a quantum-metric quantity, and the mixing term always deepens the CDW instability. This is the LL counterpart of the zero-field trend~\cite{Valenti2025,Froese2026,MoralesDuran2026}, now with an explicit kernel; it also makes the interaction select the valley with the smaller spread.
(ii) For a \emph{filled} zero-mode level, the trend reverses: the spinor structure suppresses the excitonic softening that precedes crystallization. In the massless limit there is no finite-wave-vector soft mode at all, and at finite mass the spinor geometry raises the critical coupling while the compressed Dirac spectrum lowers it.
The two statements refer to different regimes. Statement (i) concerns the energy scale of order inside one level, at vanishing LL mixing; statement (ii) concerns the coupling at which LL mixing destabilizes a filled level. Both survive static screening by gates and by the Dirac sea.

The paper is organized as follows. Section~\ref{sec:model} introduces the model and two geometric descriptors of a Dirac LL. Section~\ref{sec:partial} treats a partially filled level, and Sec.~\ref{sec:filled} the filled zero mode. Section~\ref{sec:screening} examines screening, and Sec.~\ref{sec:discussion} discusses the unified picture, its limitations and experimental implications. Technical details are collected in the Appendices.

\section{Model and Landau-level geometry}\label{sec:model}
We consider one spin and one valley $\tau=\pm1$ of the massive Dirac Hamiltonian
\begin{equation}
H_\tau=v\,(\tau\pi_x\sigma_x+\pi_y\sigma_y)+\Delta\sigma_z,\qquad \bm{\pi}=\mathbf{p}+e\mathbf{A},
\label{eq:H}
\end{equation}
with $\sigma$ acting on the sublattice (A, B) and a perpendicular field $B>0$. With $a=\ell_B(\pi_x-i\pi_y)/\sqrt{2}\hbar$, the conduction-band levels are
\begin{equation}
E_n=\sqrt{\Delta^2+2n(\hbar v/\ell_B)^2},\quad n\ge1,\qquad E_{0,\tau}=-\tau\Delta .
\label{eq:E}
\end{equation}
In the $K$ valley ($\tau=+1$) the $n\geq1$ spinor is $(u_n|n-1\rangle,v_n|n\rangle)$ and the zero mode $(0,|0\rangle)$ lies at $-\Delta$, on the valence side. In the $K'$ valley the spinor is $(u_n|n\rangle,v_n|n-1\rangle)$ and the zero mode $(|0\rangle,0)$ is the conduction-band bottom at $+\Delta$~\cite{Goerbig2011,Lado2013}. Here $|o\rangle$ is a cyclotron orbital and
\begin{equation}
w_n\equiv|u_n|^2=\tfrac12\left(1+\Delta/E_n\right).
\end{equation}
We measure energies in $E_D=\hbar v/\ell_B$ and define $\eta=\Delta/E_D$ and $\alpha_D=E_C/E_D=e^2/(\epsilon\hbar v)$, which is independent of $B$. For $\eta\gg1$ the conduction levels become parabolic with $m_\eff=\Delta/v^2$ and $\hbar\omega_c^*=E_D/\eta$, so the usual LL-mixing parameter becomes
\begin{equation}
\kappa_\eff\equiv E_C/\hbar\omega_c^*=\alpha_D\,\eta .
\end{equation}
This identification holds only for $\eta\gg1$. At finite mass the gap between the zero mode and the first excited level is $E_1-E_0=E_D(\sqrt{\eta^2+2}-\eta)$, which is smaller than $\hbar\omega_c^*=E_D/\eta$. For the filled-level problem we therefore also use
\begin{equation}
\tilde\kappa\equiv\frac{E_C}{E_1-E_0}=\frac{\alpha_D}{\sqrt{\eta^2+2}-\eta},
\label{eq:kappatilde}
\end{equation}
which reduces to $\kappa_\eff$ as $\eta\to\infty$ and remains a ratio of interaction to excitation energy for all $\eta$.
In this limit the dominant orbital is $n-1$ in valley $K$ and $n$ in valley $K'$, so the $n$th Dirac level maps onto parabolic level $N=n-1$ or $N=n$. All comparisons with parabolic levels below use this relabeling. The two valleys are then offset by $\hbar\omega_c^*$, which is the Zeeman energy of the valley-contrasting orbital moment $\pm e\hbar/2m_\eff$~\cite{Xiao2007}.

\begin{figure*}[t]
\includegraphics[width=\textwidth]{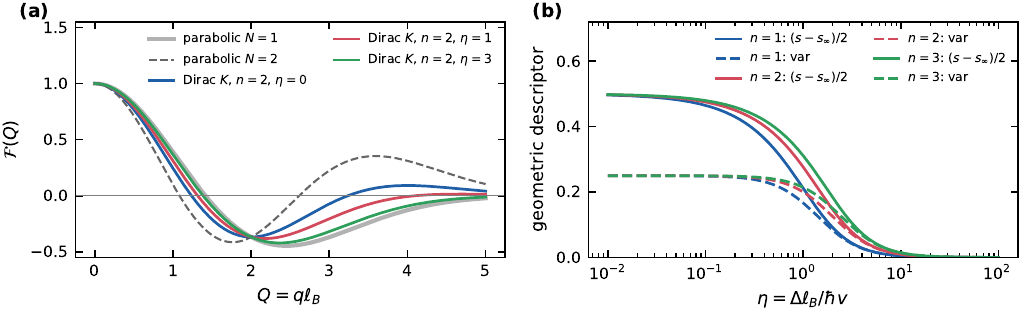}
\caption{Geometry of massive Dirac Landau levels. (a) Charge form factor of the $K$-valley $n=2$ level for several masses $\eta$, compared with parabolic levels $N=1$ (its $\eta\to\infty$ limit) and $N=2$. (b) Cyclotron spread relative to its $\eta\to\infty$ value, $(s-s_\infty)/2=1-w_n$, and orbital mixing $\var=w_n(1-w_n)$ versus $\eta$.}
\label{fig:geometry}
\end{figure*}

\paragraph*{Form factor and geometric descriptors.}
Because the Coulomb interaction does not distinguish sublattices at long wavelength, the density operator projected onto a level is the guiding-center density multiplied by the cyclotron form factor
\begin{equation}
\mathcal F(Q)=e^{-Q^2/4}\sum_o p_o L_o\!\left(Q^2/2\right),\qquad \sum_o p_o=1,
\label{eq:F}
\end{equation}
where $Q=q\ell_B$, $\bm\xi$ is the cyclotron coordinate, $L_o$ is a Laguerre polynomial and $p_o$ is the weight of cyclotron orbital $o$ ($p_o=\delta_{oN}$ for a parabolic level, and $p=(w_n,1-w_n)$ on two adjacent orbitals for a Dirac level). Equation~\eqref{eq:F} contains all the band-geometric information that enters the projected problem. We characterize it by two moments of $p_o$:
\begin{equation}
s\equiv\frac{\langle\xi^2\rangle}{\ell_B^2}=2\langle o\rangle+1,\qquad \var\equiv\langle o^2\rangle-\langle o\rangle^2 .
\label{eq:desc}
\end{equation}
The cyclotron spread $s$ is the small-$Q$ curvature of the form factor, $\mathcal F\simeq1-sQ^2/4$, and hence the quantum metric of the projected level~\cite{Provost1980,Marzari1997}; $s=2N+1$ for parabolic levels, the integrated metric trace that also characterizes generalized LLs~\cite{Liu2025GLL}, and $s=2n+1-2w_n$ for the $K$-valley Dirac level ($s=2n-1+2w_n$ in valley $K'$). The orbital mixing $\var=w_n(1-w_n)\le1/4$ vanishes for a pure LL. Figure~\ref{fig:geometry} shows how both descriptors evolve with $\eta$: the geometry crosses over from Dirac to parabolic around $\eta\sim1$, with $1-w_n\simeq n/2\eta^2$ at large $\eta$.

\section{Partially filled level: geometry deepens charge order}\label{sec:partial}
\subsection{Projected Hartree--Fock and an exact decomposition}
For a single partially filled level at filling $\nu_n$, with the levels below inert, the projected HF energy of a state with guiding-center order parameter $\varrho(\mathbf G)=\langle\bar\rho_{\mathbf G}\rangle/N_\phi$ is~\cite{KFS1996,FKS1996}
\begin{equation}
E_{\rm coh}=\frac{E_C}{2\nu_n}\sum_{\mathbf G\neq0}U_{\rm HF}(G\ell_B)\,|\varrho(\mathbf G)|^2,
\label{eq:Ecoh}
\end{equation}
with $U_{\rm HF}=U_H-U_F$,
\begin{align}
U_H(Q)&=\frac{\mathcal F(Q)^2}{Q},&
U_F(Q)&=\int_0^\infty\! dk\,\mathcal F(k)^2 J_0(kQ).
\label{eq:UHF}
\end{align}
The minimum of $U_{\rm HF}$ at $Q^*$ sets the CDW wave vector, and its depth $d=-U_{\rm HF}(Q^*)$ sets the mean-field CDW temperature, $T_c\propto\nu_n(1-\nu_n)\,d$.

Because $U_{\rm HF}$ is quadratic in $\mathcal F$, Eq.~\eqref{eq:F} gives, using $\sum_o p_o=1$, the exact identity
\begin{equation}
U_{\rm HF}[p]=\sum_o p_o U_o-\frac12\sum_{o,o'}p_op_{o'}D_{oo'},\quad D_{oo'}\equiv U_{\rm HF}[L_o-L_{o'}],
\label{eq:decomp}
\end{equation}
where $U_o$ is the parabolic kernel of orbital $o$ and $U_{\rm HF}[L_o-L_{o'}]$ is Eq.~\eqref{eq:UHF} evaluated with $\mathcal F=e^{-Q^2/4}(L_o-L_{o'})$. For a $K$-valley Dirac level this becomes
\begin{equation}
U_{\rm HF}=w_nU_{n-1}+(1-w_n)U_n-\var\cdot D_n ,
\label{eq:decomp2}
\end{equation}
and in valley $K'$ the weights $w_n$ and $1-w_n$ are interchanged.
The first two terms interpolate linearly between pure LLs; all additional effects of the spinor sit in the last term. The identity $L_{n-1}-L_n=(x/n)L^{(1)}_{n-1}(x)$, with $x=Q^2/2$, shows that the mixing kernel is built from
\begin{equation}
e^{-x}\left(L_{n-1}-L_n\right)^2=\frac{x}{n}\,\big|F_{n,n-1}(Q)\big|^2,
\label{eq:Dkernel}
\end{equation}
where $F_{n,n-1}=\langle n|e^{i\mathbf q\cdot\bm\xi}|n-1\rangle$ is the cyclotron-transition form factor. $D_n$ is therefore the projected interaction of the inter-orbital (cyclotron-transition) density, whose small-$Q$ weight $|F_{n,n-1}|^2\simeq nQ^2/2$ is again a quantum-metric quantity. Equation~\eqref{eq:decomp2} holds numerically to $10^{-14}$.

\subsection{Wave vector set by the spread, depth deepened by mixing}
\begin{figure*}[t]
\includegraphics[width=\textwidth]{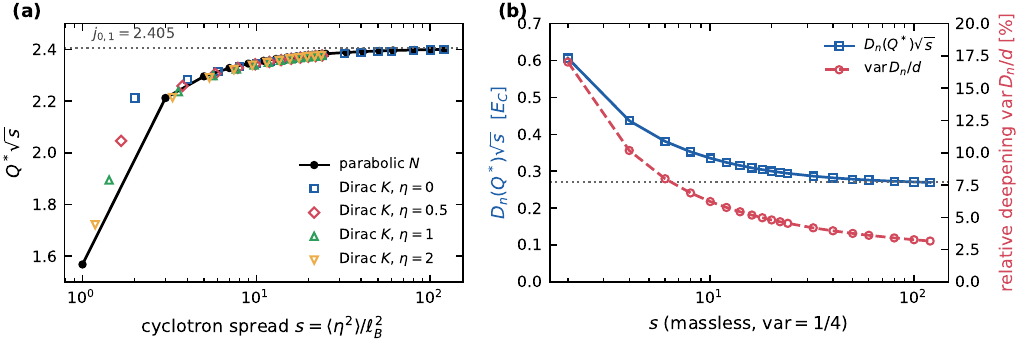}
\caption{Geometric scaling of the projected-HF CDW instability. (a) $Q^*\sqrt{s}$ versus the cyclotron spread for parabolic levels ($N\le60$) and $K$-valley Dirac levels at several $\eta$; the dotted line is $j_{0,1}$. (b) Mixing kernel at the CDW wave vector, $D_n(Q^*)\sqrt{s}$ (left axis, dotted line $0.27E_C$), and the relative deepening $\var\,D_n/d$ (right axis) for massless levels.}
\label{fig:scaling}
\end{figure*}

For large orbital index, $e^{-x/2}L_o(x)\simeq J_0(QR_o)$ with $R_o=\sqrt{2o+1}$. Averaging over $p_o$ gives $\langle J_0(QR_o)\rangle=J_0(Q\sqrt{s})+O(\var\,Q^2/s)$. The nodes of the form factor, which control the Hartree minimum and hence $Q^*$, therefore sit at
\begin{equation}
Q^*\simeq j_{0,1}/\sqrt{s},\qquad j_{0,1}=2.405,
\label{eq:Qstar}
\end{equation}
with relative corrections of order $\var/s^2$. This generalizes the classic result $Q^*\simeq2.4/R_c$~\cite{KFS1996} by replacing the cyclotron radius with the spread defined by the quantum metric. Figure~\ref{fig:scaling}(a) confirms it: all Dirac levels at all masses collapse onto the parabolic curve $Q^*(s)$, within $1.3\%$ for $s\geq3$, and $Q^*\sqrt{s}\to2.40$ for both families at large $s$. Only the lowest $K$-valley level ($n=1$, $s<3$), which mixes orbitals $0$ and $1$, deviates appreciably, by up to $10\%$.

Evaluating Eq.~\eqref{eq:decomp2} at $Q^*$ gives the depth exactly as
\begin{equation}
d=d_{\rm lin}+\var\cdot D_n(Q^*),
\label{eq:depth}
\end{equation}
where $d_{\rm lin}=-w_nU_{n-1}(Q^*)-(1-w_n)U_n(Q^*)$ is the linear interpolation of the two parabolic kernels at the same wave vector. We find $D_n(Q^*)>0$ for every level examined ($n\leq60$): orbital mixing always deepens the CDW. As shown in Fig.~\ref{fig:scaling}(b), $D_n(Q^*)\sqrt{s}$ approaches $0.27E_C$ at large $s$, while the mixing contribution $\var\,D_n/d$ falls from $17\%$ for $n=1$ to $8\%$ for $n=3$ and $3\%$ for $n=60$. The slow decrease reflects the logarithmic growth of $d\sqrt{s}$ coming from the exchange term.

The comparison relevant for experiment is with the parabolic level that the Dirac level becomes as $\eta\to\infty$. For the massless $n=1$ level, $d=0.630E_C$ ($d_{\rm lin}=0.523E_C$), compared with $0.557E_C$ for its parabolic counterpart $N=0$, a net deepening of $13\%$. For $n=2$ and $3$ the net deepening relative to $N=1$ and $2$ is $4\%$ and $3\%$. The net effect is smaller than the mixing contribution because the larger spread of the Dirac level partly offsets it.

The same decomposition decides which valley hosts the CDW. For $n\geq1$ the two valleys are degenerate, and their form factors differ only by the exchange $w_n\leftrightarrow1-w_n$. The $K$ valley, whose dominant orbital is $n-1$, has the smaller spread and the deeper minimum: at $\eta=1$ the depth exceeds that of $K'$ by $6\%$, $4\%$ and $2.5\%$ for $n=1$, $2$ and $3$, and the difference grows with $\eta$. Within HF a partially filled level of a massive Dirac system therefore orders in the $K$ valley, and all results below refer to it.

In short, within a partially filled level the quantum metric fixes the length scale of charge order and the spinor-induced orbital mixing strengthens it.

\subsection{Phase competition}
\begin{figure*}[t]
\includegraphics[width=\textwidth]{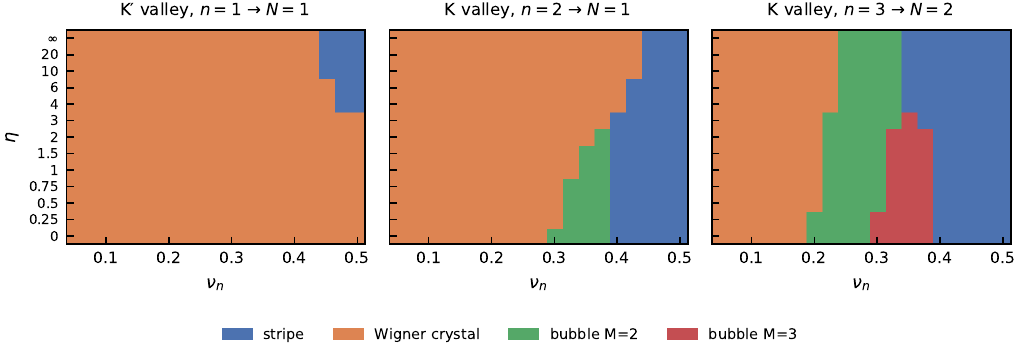}
\caption{Projected-HF phase diagrams versus filling $\nu_n$ and mass $\eta$ for three conduction levels, labeled by their Dirac index $n$ and their $\eta\to\infty$ parabolic counterpart $N$.}
\label{fig:phases}
\end{figure*}

We compare the cohesive energies [Eq.~\eqref{eq:Ecoh}] of unidirectional stripes (period optimized), Wigner crystals (one electron per site, coherent-state guiding centers), and triangular bubble crystals with $M=2,\dots,8$ electrons per site, using the standard ansatz shapes~\cite{FKS1996,Cote1991}, for $0<\nu_n\le1/2$; particle--hole symmetry gives the rest. Figure~\ref{fig:phases} shows the lowest-energy state as a function of $\nu_n$ and $\eta$ for three levels. The $K'$-valley zero mode is $\eta$ independent and identical to the parabolic lowest LL, which provides a built-in check. The massless $n=1$ level is a Wigner crystal for all $\nu_n\le1/2$, the massless $n=2$ level hosts an $M=2$ bubble phase for $0.29\lesssim\nu_n\lesssim0.39$, and the massless $n=3$ level hosts $M=2$ and $M=3$ bubbles. The Wigner--bubble boundary of the massless $n=2$ level agrees with earlier HF results for graphene ($\nu_n\simeq0.28$~\cite{Zhang2007}). At larger $\nu_n$ that study finds the $M=2$ bubble up to $\nu_n\simeq0.43$ followed by an anisotropic Wigner crystal; our candidate set contains no anisotropic or modulated crystals, so we find a stripe above $\nu_n\simeq0.39$ instead. The boundaries toward stripes quoted below share this restriction, whereas the Wigner--bubble boundaries do not. As $\eta$ increases, each diagram evolves continuously into that of the corresponding parabolic level: for $K$, $n=2\to N=1$ the bubble phase disappears and the Wigner crystal extends to $\nu_n\simeq0.44$; for $K$, $n=3\to N=2$ the $M=3$ bubble disappears and the stripe boundary moves down to $\nu_n\simeq0.34$. HF cannot describe quantum liquids; for the $n=1$ level of graphene, liquids are known to win at commensurate fractions~\cite{Knoester2016}, so the Wigner crystal there is relevant only away from them.

\section{Filled zero mode: geometry suppresses the soft mode}\label{sec:filled}
\subsection{Model and benchmark}
We now consider the massive Dirac analog of the $\nu=1$ problem: the $K'$ zero mode is completely filled, conduction levels $n=1,\dots,N_c$ are empty, and the valence band is frozen, its exchange and polarization being absorbed into $v$, $\Delta$ and $\epsilon$ (screening is restored in Sec.~\ref{sec:screening}). Collective modes follow from TDHF in the $0\to n$ particle--hole channels,
\begin{equation}
\begin{aligned}
\mathcal L&=\begin{pmatrix}A&B\\-B^*&-A^*\end{pmatrix},\\
\omega_j^2 &=\mathrm{eig}\big[(A-B)^{1/2}(A+B)(A-B)^{1/2}\big],
\end{aligned}
\end{equation}
where $B$ couples the reverse particle--hole channel. The uniform state becomes unstable when $\lambda_{\min}(A+B)$ reaches zero at some $Q_c$, i.e., when the Thouless Hessian acquires a zero mode~\cite{Thouless1961}; this is an HF spinodal. The static density response $\chi(Q,0)=-\pi^{-1}\mathbf z^{\sf T}(A+B)^{-1}\mathbf z$ diverges there.

The spinor enters in three places. The density vertex becomes $z_n=u_nF_{n0}$, the exchange self-energy becomes $\Sigma_n=w_n\Sigma_n^{\rm par}$ (with $\Sigma_0=\Sigma_0^{\rm par}$), and the exchange kernel acquires a second sublattice term. Every matrix element is a finite combination of parabolic ones with shifted orbital indices (Appendix~\ref{app:tdhf}). As $\eta\to\infty$, $\eta A$ and $\eta B$ converge to the parabolic matrices at $\kappa=\alpha_D\eta$, with errors scaling as $\eta^{-2}$.

For the parabolic case our implementation gives $\kappa_c=15.465$ and $Q_c\ell_B=2.655$, slightly below $G_1\ell_B=2.694$ of the triangular Wigner lattice. Two independent codes agree to $10^{-10}$, Kohn's theorem~\cite{Kohn1961} and the $f$-sum rule are satisfied, and the Tamm--Dancoff approximation ($B=0$) overestimates the threshold roughly fivefold ($\kappa_c\approx75$). This parabolic threshold corresponds to $r_s=\sqrt{2}\kappa_c=21.9$, well below the correlated estimate of the $\nu=1$ liquid--crystal transition, $r_s\approx47$~\cite{Reddy2025}. Below we therefore focus on how $\eta$ shifts the threshold relative to its parabolic value rather than on absolute numbers.

\subsection{Thresholds}
\begin{figure*}[t]
\includegraphics[width=\textwidth]{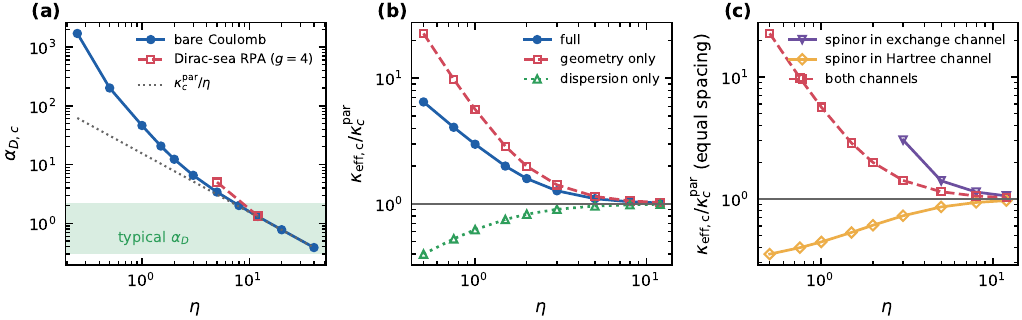}
\caption{Soft-mode threshold of the filled $K'$ zero mode (frozen-sea TDHF, $N_c=12$). (a) Critical coupling $\alpha_{D,c}(\eta)$ for bare Coulomb (no softening at $\eta=0$) and with Dirac-sea RPA screening (no softening for $\eta\lesssim3.5$); the shaded band marks typical $\alpha_D$. (b) Critical effective coupling relative to the parabolic value for the full model, with only the Dirac spinor (equally spaced spectrum, ``geometry only''), and with only the Dirac spectrum (pure LL orbitals, ``dispersion only''). (c) Geometry-only model with the spinor weights kept only in the exchange channel ($\Sigma$ and its kernel) or only in the Hartree channel; the exchange-only variant shows no softening for $\eta\le2$.}
\label{fig:filled}
\end{figure*}

Figure~\ref{fig:filled}(a) shows the critical coupling $\alpha_{D,c}(\eta)$. In the massless limit there is no finite-$Q$ soft mode at any coupling. Since the kinetic term is positive, it suffices to show that $M(Q)\equiv\lim_{\alpha_D\to\infty}(A+B)/\alpha_D$ is positive definite. Its lowest eigenvalue decreases monotonically with $Q$, roughly as $Q^{-2}$, and remains positive for all $Q\ell_B\le15$ once $N_c\gtrsim Q^2\ell_B^2/2$; it is converged to four digits with $N_c=160$ (Appendix~\ref{app:numerics}). The massless filled zero mode is therefore marginal but stable. At small mass a threshold appears and diverges roughly as $\eta^{-2}$ ($\alpha_{D,c}\approx190$ at $\eta=0.5$ and $\approx1300$ at $\eta=0.2$). At larger mass it remains large: $\alpha_{D,c}=46.2$, $12.3$ and $3.40$ at $\eta=1$, $2$ and $5$. Typical couplings $\alpha_D\lesssim2.2$ require $\eta\gtrsim8$. Expressed through the effective coupling, $\kappa_{\eff,c}=\alpha_{D,c}\eta$ decreases monotonically from above toward the parabolic value ($46.2$, $24.6$, $17.0$ and $15.74$ at $\eta=1$, $2$, $5$ and $12$) [Fig.~\ref{fig:filled}(b)], and $Q_c$ decreases from $3.0$ at $\eta=0.5$ to $2.655$. In terms of the gap-based coupling of Eq.~\eqref{eq:kappatilde}, $\tilde\kappa_c=63.1$, $27.3$ and $17.3$ at $\eta=1$, $2$ and $5$. Increasing $N_c$ from $12$ to $20$ changes $\alpha_{D,c}$ by less than $0.2\%$ at $\eta=1$.

\subsection{Geometry versus dispersion}
The Dirac model differs from the parabolic one in two ways: the spinor (geometry) and the spectrum, which is compressed because $E_n-E_0$ grows sublinearly in $n$. We separate them by replacing one at a time [Fig.~\ref{fig:filled}(b)]. With the Dirac spinor and an equally spaced spectrum, the threshold rises strongly ($\kappa_{\eff,c}=87.5$ at $\eta=1$). With the Dirac spectrum and pure LL orbitals it falls ($9.6$ at $\eta=1$), because the closer-spaced higher levels join the soft mode more easily. The full model ($46.2$) lies between, and for $\eta\gtrsim1.5$ the two effects are approximately additive in $\ln\kappa_{\eff,c}$, to within $10\%$. Part of the dispersion effect in these numbers is a normalization artifact, because $\kappa_\eff$ overestimates the first gap at small $\eta$. Measured by $\tilde\kappa_c$, the dispersion-only threshold is $13.2$, $14.2$ and $15.2$ at $\eta=1$, $2$ and $5$, i.e., $15\%$, $8\%$ and $2\%$ below the parabolic value, whereas the geometry-only model, for which $\tilde\kappa=\kappa_\eff$, lies $466\%$, $100\%$ and $15\%$ above it. The geometric effect thus dominates in either normalization.

To locate the geometric effect, we keep the spinor weights in only one conserving channel [Fig.~\ref{fig:filled}(c)]. With the weights only in the exchange channel (self-energy together with its kernel), the soft mode disappears for $\eta\leq2$ and is strongly suppressed beyond. With the weights only in the Hartree channel (density vertex), the system becomes \emph{less} stable. The mechanism is excitonic. The soft mode is a finite-momentum electron--hole pair bound to zero energy by exchange. The excited level carries weight $1-w_n$ on the sublattice that the zero mode does not occupy, so the electron--hole overlap and the exchange binding are reduced, while the zero-mode self-energy $\Sigma_0$ is unaffected and the particle--hole gap is enhanced. This is an inter-level (spinor-overlap) geometric effect, distinct from the intra-level form-factor effect of Sec.~\ref{sec:partial}, and it acts in the opposite direction. The same ingredient, an exchange penalty from misaligned spinors, produces the halo Wigner crystal of $\lambda$-jellium at zero field~\cite{Soejima2025}; in the filled LL it instead protects the uniform state.

\section{Robustness against screening}\label{sec:screening}
We test both conclusions with two static screening models, $U(q)\to U(q)/\epsilon(q)$. The first is a symmetric dual gate at distance $d=3\ell_B$, $\epsilon=\coth(qd)$. The second is RPA screening by $g=4$ filled massive Dirac seas, $\epsilon(q)=1+g\,(2\pi\alpha_D/q)\,\Pi(q)$, where $\Pi$ is the zero-field interband polarization (Appendix~\ref{app:screening}). For $\eta=0$ this gives the familiar $\epsilon=1+\pi\alpha_D/2$~\cite{Kotov2012}. For $\eta>0$ the polarization agrees with the static limit of the gapped-graphene result~\cite{Pyatkovskiy2009} and vanishes as $\Pi\simeq q^2/12\pi\eta$ at long wavelength. In TDHF, $\epsilon$ is updated consistently as $\alpha_D$ is scanned.

\begin{figure*}[t]
\includegraphics[width=\textwidth]{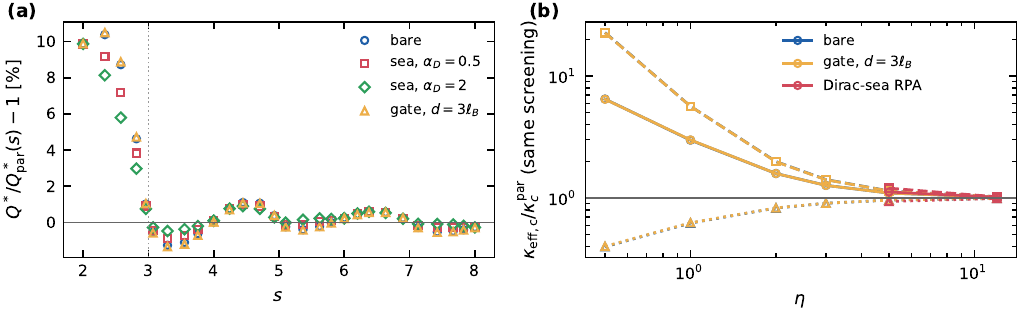}
\caption{Screening robustness. (a) Deviation of $Q^*$ from the parabolic $Q^*(s)$ curve for bare Coulomb, Dirac-sea RPA screening ($g=4$; $\alpha_D=0.5$ and $2$) and a dual gate. (b) $\kappa_{\eff,c}$ relative to the parabolic model with the same screening: full model (solid), geometry only (dashed) and dispersion only (dotted). With Dirac-sea screening, softening exists only for $\eta\gtrsim4$.}
\label{fig:robust}
\end{figure*}

Figure~\ref{fig:robust}(a) shows that the spread collapse of $Q^*$ survives in all cases (deviation $\leq1.35\%$ for $s\geq3$), and the mixing kernel stays positive for every level. Between $96\%$ and $100\%$ of the cells of the phase diagrams are unchanged; the changes occur only at phase boundaries. For $\eta=0$ the Dirac-sea screening is $q$ independent and only rescales the projected interaction, so the projected-HF results are exactly unchanged.

For the filled zero mode, the gate leaves the picture essentially intact [Fig.~\ref{fig:robust}(b)]. Dirac-sea screening has a stronger effect: because $\epsilon$ grows with $\alpha_D$, the effective coupling saturates, and no softening occurs for $\eta\leq3.5$ for any $\alpha_D$---also when the spinor and spectrum are both made parabolic, so this suppression is a screening effect. Softening appears near $\eta\approx4$ ($\alpha_{D,c}\approx13$), and the requirement $\alpha_D\lesssim2.2$ still implies $\eta\gtrsim8$ ($\alpha_{D,c}=2.16$ at $\eta=8$, compared with $2.01$ unscreened). Wherever a threshold exists, the spinor raises it and the Dirac spectrum lowers it, as in Sec.~\ref{sec:filled}.

\section{Discussion}\label{sec:discussion}
\paragraph*{Unified picture.}
The same spinor enters the two problems through different matrix elements. In a partially filled level it changes only the \emph{intra-level} form factor $\mathcal F_{nn}$: the spread $s$ fixes the scale of the instability and the mixing variance adds an attractive term [Eqs.~\eqref{eq:decomp2}--\eqref{eq:depth}]. For a filled level, the instability is excitonic and is controlled by \emph{inter-level} overlaps between the filled and empty spinors. Sublattice mismatch weakens these overlaps and hence the exchange binding. Whether band geometry favors charge order is therefore not a property of the band alone but of the band together with the reference state. The two results are not two points of one phase diagram: the partially filled result holds at vanishing LL mixing and concerns the energy scale of order, while the filled-level result concerns the strength of LL mixing needed to destabilize the uniform state. This complements zero-field studies, in which Berry curvature changes the \emph{topology} of the crystal~\cite{Dong2024,Soejima2024,Tan2024}: here geometry changes its \emph{stability}, and in a direction that depends on filling.

\paragraph*{Relation to zero-field studies.}
Our partially filled result agrees in sign with the zero-field finding that geometry promotes crystallization~\cite{Valenti2025,Froese2026,MoralesDuran2026}, and Eq.~\eqref{eq:decomp2} supplies a mechanism in the LL setting: the gain is the interaction of the cyclotron-transition density, weighted by the orbital-mixing variance. Two related ideas should be distinguished from ours. Morales-Dur\'an \emph{et al.}~\cite{MoralesDuran2026} find that the liquid--crystal boundary is set by the zero-point spread of the localized crystal orbitals, a quantum Lindemann criterion. Our spread $s$ is a property of the band, the cyclotron spread of the projected level, and it fixes the CDW wave vector [Eq.~\eqref{eq:Qstar}] rather than the melting point. Froese \emph{et al.}~\cite{Froese2026} resolve the TDHF response of $\lambda$-jellium by orbital and find that spectral weight lost from the total density moves to an out-of-phase inter-orbital mode. The mixing kernel $D_n$ is the static analog of this channel, since it is built from the inter-orbital density $F_{n,n-1}$ [Eq.~\eqref{eq:Dkernel}]. The ideal-band mapping of Wang \emph{et al.}~\cite{Wang2021} likewise attributes the effect of non-uniform geometry to a modified interaction; here the band geometry is uniform within each LL and enters only through the orbital weights $p_o$, which makes the decomposition exact. Geometry-driven reshaping of the crystal charge distribution has been found in several zero-field models~\cite{Soejima2025,Desrochers2026,Zhuang2026}; in the LL setting the corresponding statement is that the CDW period follows $\sqrt s$. The microscopic ingredient of our filled-level result, the exchange penalty of misaligned spinors, is known from $\lambda$-jellium~\cite{Soejima2025}. We are not aware, however, of a zero-field counterpart of its consequence here, in which the same spinor that deepens a partial-filling CDW raises the excitonic threshold of a filled level.

\paragraph*{Experimental implications.}
With $E_D\approx25.6\,\mathrm{meV}\times(v/10^6\,\mathrm{m\,s^{-1}})\sqrt{B/\mathrm T}$, graphene aligned with hBN, whose gap reaches $\sim30\,$meV~\cite{Hunt2013}, has $\eta\lesssim0.2$ at $10\,$T. Its partially filled levels are in the regime of maximal mixing, where charge order is deepest, whereas a filled zero mode lies far from any soft-mode instability. Monolayer MoS$_2$-type materials ($\Delta\approx0.83\,$eV, $\hbar v\approx0.35\,$eV\,nm~\cite{Xiao2012}) have $\eta\approx19$ at $10\,$T and are effectively parabolic, with $\kappa_\eff\approx78/\epsilon_r$. Their $\nu=1$ state is the filled $K'$ zero mode studied in Sec.~\ref{sec:filled}, and its magnetoexciton spectra are now being explored~\cite{Sadecka2026}; at $\eta\approx19$ it lies in the parabolic regime of Fig.~\ref{fig:filled}, where the HF spinodal is at $\kappa_\eff\approx15.5$. The most direct test of Eq.~\eqref{eq:Qstar} is the CDW period in a gapped Dirac system, which should follow the spread $\sqrt{s}$ rather than the cyclotron radius of the nominal level index.

\paragraph*{Limitations.}
All results are mean field, and LL mixing, which is not small for $\kappa_\eff\gtrsim1$, enters only through the TDHF kernel rather than through a controlled expansion~\cite{Sodemann2013}. HF overestimates crystallization: the correlated $\nu=1$ transition lies at $r_s\approx47$~\cite{Reddy2025}, far beyond our HF spinodal, and a soft roton is expected to trigger a first-order transition to a Hall crystal before the spinodal is reached~\cite{MayMann2026}. We therefore emphasize trends in $\eta$ at fixed $\kappa_\eff$, which involve ratios of HF energies, rather than absolute thresholds. We treated a single valley and spin, neglected valley coherence and lattice-scale anisotropies, and treated the Dirac sea either as frozen or through static RPA. The frozen sea is least justified at small $\eta$, where valence-to-conduction transitions cost $E_n+E_m$, comparable to the retained $0\to n$ transitions; the massless statements of Sec.~\ref{sec:filled} should be read within this model. The ultraviolet sensitivity of the sea, including the cutoff-dependent velocity renormalization~\cite{Shizuya2010} and the anomalous $f$-sum rule~\cite{Sabio2008,Throckmorton2018}, is absorbed into the parameters.

\paragraph*{Outlook.}
Equation~\eqref{eq:decomp} holds for any orbital distribution $p_o$. It therefore applies directly to chiral $J$-layer models, whose LLs mix more than two orbitals and whose zero-field bands carry Berry flux $J\pi$, the setting of anomalous Hall crystals~\cite{Dong2024}. Extending the present analysis to such spinors, and to zero field, would test whether the opposite-sign action of geometry persists when Berry curvature can also change the crystal topology.

\section{Conclusion}
Using the mass of Dirac electrons as a continuous geometric knob at fixed effective coupling, we found that Landau-level band geometry acts on charge order in opposite directions in a partially filled level and in the filled zero-mode level. In partially filled levels an exact decomposition shows that the quantum metric sets the CDW wave vector, $Q^*\simeq j_{0,1}/\sqrt{s}$, and that orbital mixing always deepens the instability and selects the valley with the smaller spread. For the filled zero mode, the spinor geometry suppresses excitonic softening through the exchange channel, while the compressed Dirac spectrum promotes it. These conclusions are robust to static screening.

\begin{acknowledgments}
We thank J. Liu and A. H. MacDonald for helpful discussions. We acknowledge support from the Longgang Laboratory for Advanced Quantum Technology. This work was partially supported by the Ministry of Education, Singapore, under its award to the Research Centre of Excellence at the Institute of Functional Intelligent Materials (I-FIM, project No.~EDUNC-33-18-279-V12).
\end{acknowledgments}

\appendix
\section{Dirac TDHF matrix elements}\label{app:tdhf}
We write the cyclotron form factors as $F_{mm'}(\mathbf k)=i^{|m-m'|}e^{i(m-m')\theta_{\mathbf k}}\,r_{mm'}(k)$ with real radial functions $r_{mm'}$ and work in the real gauge of Ref.~\cite{Kallin1984}. In units of $E_D$, the blocks for the $0\to n$ channels ($n=1,\dots,N_c$) of the filled $K'$ zero mode are
\begin{align}
A_{nm}&=\delta_{nm}\big[E_n-E_0+\alpha_D(w_n\sigma_n-\sigma_0)\big]\nonumber\\
&\quad+\alpha_D\Big[\frac{z_nz_m}{Q}-u_nu_mX^A_{nm}-v_nv_mX^{A'}_{nm}\Big],\\
B_{nm}&=\alpha_D\Big[\frac{z_nz_m}{Q}-u_nu_mX^B_{nm}\Big],
\end{align}
with $z_n=u_n r_{n0}(Q)$, $\sigma_n=-\Gamma(n+\tfrac12)/(\sqrt2\,n!)$ and
\begin{align}
X^A_{nm}&=\int_0^\infty\!dk\,r_{nm}(k)r_{00}(k)J_{|n-m|}(kQ),\nonumber\\
X^{A'}_{nm}&=\int_0^\infty\!dk\,r_{n-1,m-1}(k)r_{00}(k)J_{|n-m|}(kQ),\\
X^B_{nm}&=\int_0^\infty\!dk\,r_{n0}(k)r_{m0}(k)J_{n+m}(kQ).\nonumber
\end{align}
The kernel $X^{A'}$ is the only new ingredient. Its angular structure depends only on $n-m$, so it carries the same gauge phases as $X^A$; we verified this against a direct two-dimensional integration with complex form factors (agreement to $10^{-8}$). For the ``geometry-only'' variant we replace $E_n-E_0$ by $n\,\hbar\omega_c^*=n/\eta$; for the ``dispersion-only'' variant we set $w_n=1$. The channel-resolved variants keep $w_n$ either in $z_n$ (Hartree) or in $\{\sigma_n,X^A,X^{A'},X^B\}$ (exchange), so that each self-energy stays paired with its kernel. For any truncation, the identity $\sum_j\omega_jZ_j=(2\pi)^{-1}\mathbf z^{\sf T}(A-B)\mathbf z$ (Thouless)~\cite{Thouless1961} is satisfied to machine precision.

\section{Numerical details}\label{app:numerics}
Projected-HF Fock kernels are tabulated with 2500-point Gauss--Legendre quadrature and checked against adaptive quadrature ($<10^{-8}$). Lattice sums use reciprocal vectors up to $G\ell_B=60$. Stripe periods are optimized continuously, and bubble crystals use the uniform-disk ansatz $\varrho_M(G)=\nu_n\,2J_1(GR_M)/(GR_M)$ with $R_M=\sqrt{2M}\ell_B$; the Wigner crystal uses $\varrho_1=\nu_ne^{-G^2\ell_B^2/4}$. TDHF thresholds are obtained by minimizing $\lambda_{\min}(A+B)$ over $Q$ and solving for $\alpha_D$ by bisection; $N_c=12$ unless stated, with convergence checked up to $N_c=20$. For the massless limit we evaluated $M(Q)$ on a grid $Q\ell_B=3.2$--$16$ with $N_c=20$, $40$, $80$ and $160$. At fixed $Q$, $\lambda_{\min}$ is converged once $N_c\gtrsim Q^2\ell_B^2/2$ (e.g., $9.2\times10^{-4}$ at $Q\ell_B=8.4$ and $3.3\times10^{-4}$ at $Q\ell_B=14.8$ for $N_c=160$); for smaller $N_c$ the truncation raises $\lambda_{\min}$ at large $Q$. The data underlying the figures are available from the authors upon reasonable request.

\section{Dirac-sea polarization}\label{app:screening}
For one filled massive Dirac valence band ($\ell_B=E_D=1$),
\begin{equation}
\Pi(q)=2\!\int\!\frac{d^2k}{(2\pi)^2}\,\frac{|\langle+,\mathbf k+\mathbf q|-,\mathbf k\rangle|^2}{E_{\mathbf k}+E_{\mathbf k+\mathbf q}},
\end{equation}
with $E_{\mathbf k}=\sqrt{\eta^2+k^2}$ and $|\langle+,\mathbf k'|-,\mathbf k\rangle|^2=\tfrac12[1-(\eta^2+\mathbf k\cdot\mathbf k')/E_{\mathbf k}E_{\mathbf k'}]$. We evaluate it by direct quadrature with an analytic ultraviolet tail. It reproduces $\Pi=q/16$ for $\eta=0$ to $0.2\%$ and $\Pi\simeq q^2/12\pi\eta$ for $q\ll\eta$ to $0.5\%$. Using the zero-field polarization in a magnetic field is the standard static approximation for the screening of LL interactions by remote bands~\cite{Aleiner1995,Kotov2012}.

\bibliography{refs}

\end{document}